\documentclass[letterpaper]{article}
\usepackage{aaai2027}
\usepackage[hyphens]{url}
\usepackage{graphicx}
\usepackage{natbib}
\usepackage{caption}
\usepackage{booktabs}
\usepackage{colortbl}
\usepackage{amsmath}
\usepackage{amssymb}
\graphicspath{{figures/}}

\title{EchoSeal: Robust Message-Conditioned Generative Speech Watermarking across Frozen Neural Vocoders}

\author{
    Jihao Hou\textsuperscript{\rm 1},
    Xue Ouyang\textsuperscript{\rm 1},
    Sunwei Yan\textsuperscript{\rm 1},
    Wenxuan Wei\textsuperscript{\rm 1},\\
    Chaoxun Ma\textsuperscript{\rm 1},
    Chunhui Wang\textsuperscript{\rm 2}\thanks{Corresponding authors.},
    Hao Li\textsuperscript{\rm 1}\footnotemark[1]
}
\affiliations{
    \textsuperscript{\rm 1}Yunnan University, Kunming, China\\
    \textsuperscript{\rm 2}JD Explore Academy\\
    jihao.hou@stu.ynu.edu.cn, wangchunhui.52@jd.com, lihao707@ynu.edu.cn
}

\begin{document}

\maketitle

\begin{abstract}
Neural vocoders achieve high-quality speech synthesis, yet adding new capabilities without modifying pretrained models remains challenging. Existing speech watermarking approaches mainly rely on waveform-level post-processing or are tailored to specific generative architectures, limiting their ability to exploit internal acoustic representations while preserving the original synthesis capability. We propose EchoSeal, a lightweight message-conditioned generative watermarking framework that equips frozen neural vocoders with intrinsic watermarking capability. EchoSeal introduces a plug-in adaptation interface that encodes binary messages into continuous watermark tokens and injects message-conditioned residuals into intermediate vocoder features through gated cross-attention, while keeping the pretrained backbone unchanged. By adapting internal acoustic representations rather than post-processing generated waveforms, EchoSeal preserves the pretrained generation mapping while enabling robust message recovery across feed-forward GAN and iterative diffusion vocoders. Across GAN and diffusion vocoders, EchoSeal achieves bit accuracies of 100\%, 99.95\%, and 99.68\% on directly generated watermarked speech using BigVGAN, DiffWave, and HiFi-GAN, respectively, while the best-performing implementation retains 97.78\% average accuracy under compound attacks. Relative to the corresponding frozen vocoders, PESQ decreases by no more than 0.1010, and the lightest configuration requires only 1.22M trainable parameters.
\end{abstract}

\section{Introduction}

High-fidelity neural vocoders are essential to modern text-to-speech and voice-conversion systems \citep{hifigan2020,bigvgan2022,diffwave2020}. Yet pretrained vocoders are typically deployed as fixed synthesizers, making post-training capability extension difficult. This deployment preserves reproducibility but limits downstream controls such as provenance. Updating the full generator is expensive and may alter its synthesis behavior, whereas post-generation modules cannot access internal acoustic representations. The challenge is to add functionality while preserving pretrained parameters and generation quality.

\begin{figure}[t]
\centering
\includegraphics[width=\columnwidth]{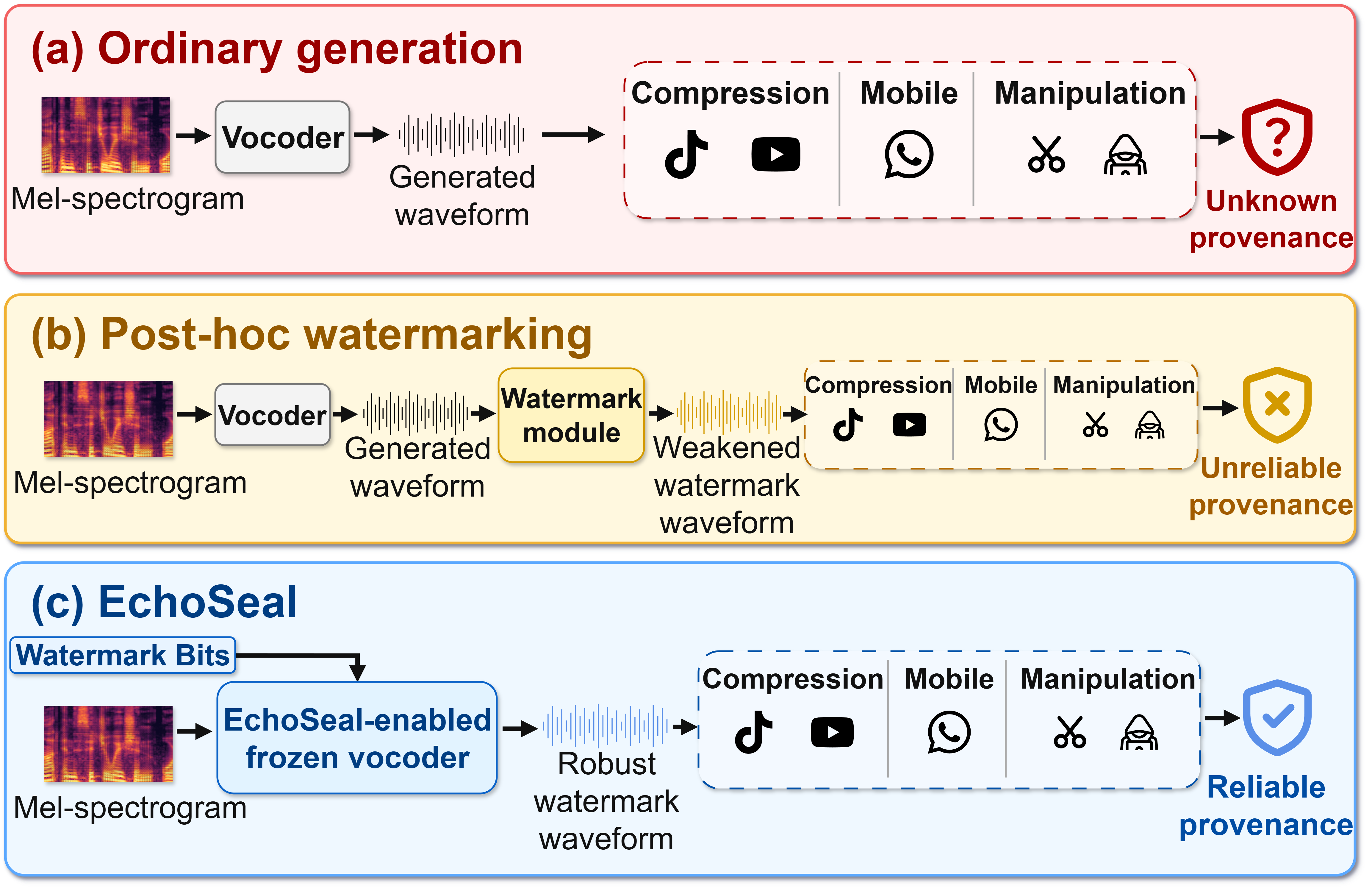}
\caption{Unlike post-hoc waveform processing, EchoSeal injects message-conditioned residuals into intermediate features of a frozen vocoder, keeping the mel-spectrogram input unchanged.}
\label{fig:motivation}
\end{figure}

Speech watermarking provides a representative test of this problem: provenance must be inserted without degrading speech quality and remain recoverable after distribution. Most deep watermarking methods are post hoc. AudioSeal and WavMark operate on completed waveforms and remain independent of the upstream synthesizer, but cannot exploit its intermediate representations \citep{audioseal2024,wavmark2023}. Their portability is useful in black-box settings, but it separates message insertion from the model that constructs temporal and spectral structure. Generative methods move insertion into synthesis, yet often depend on a specific mechanism; GROOT, for example, targets diffusion-based generation \citep{groot2024}. A reusable in-generation watermarking interface for heterogeneous frozen vocoders remains missing.

We formulate this interface as message-conditioned adaptation of intermediate vocoder representations. It must map discrete messages to continuous conditioning, inject them into hidden acoustic features without changing feature dimensionality or disrupting speech fidelity, and aggregate evidence across temporal regions that may be distorted independently. The conditioning should vary with local acoustic context rather than impose an identical perturbation everywhere. Because transmission artifacts may affect only part of an utterance, the final decision should combine multiple observations of the same message.

EchoSeal addresses these requirements by mapping binary messages to continuous watermark tokens and transforming them into residuals over intermediate features through gated cross-attention. Each residual is written back through a learnable gate without changing feature dimensionality. The vocoder remains frozen, and only the message encoder, injection adapters, and detector are optimized. With the adapters disabled, the same checkpoint follows its original synthesis path; enabling them adds message conditioning without replacing or duplicating the generator, making watermarking an attached capability rather than a second synthesis model. This separation keeps capability-specific parameters independent of the synthesis parameters and allows one pretrained checkpoint to support both original and watermarked generation.

Temporal broadcasting inserts the same message into multiple non-overlapping windows, while consensus decoding aggregates window-level bit logits into an utterance-level estimate. Evidence from different regions can thus complement locally distorted windows. The same adaptation principle covers feed-forward GAN and iterative diffusion vocoders: adapters connect to intermediate synthesis features in BigVGAN and HiFi-GAN, and to selected residual blocks and reverse-diffusion steps in DiffWave. Message representation, gated injection, and detection remain unchanged. This separation preserves a common watermarking interface even though the synthesis computation differs substantially across the two model families. Although attachment locations differ, the token semantics and recovery objective are shared, avoiding a separate message pathway for each generator.

Our contributions are summarized as follows:
\begin{itemize}
    \item \textbf{Capability-preserving generative watermarking.} EchoSeal equips frozen neural vocoders with in-generation multi-bit watermarking without retraining the generator.

    \item \textbf{Message-conditioned feature adaptation.} Gated cross-attention maps continuous message tokens to dimension-preserving residuals conditioned on intermediate acoustic features.

    \item \textbf{Temporal broadcasting and consensus decoding.} Window-level insertion and logit aggregation consolidate message evidence distributed over time.

    \item \textbf{Cross-vocoder adaptation and robustness.} A common interface spans GAN and diffusion vocoders and supports recovery under acoustic, conventional-codec, neural-codec, and compound distortions.
\end{itemize}

\section{Related Work}

\noindent\textbf{Post-hoc speech watermarking.}
Classical audio watermarking uses time-domain and spread-spectrum designs \citep{bassia2001,kirovski2003,hua2016review}, whereas neural systems jointly learn insertion and recovery \citep{pavlovic2022}. Post-hoc methods include spectrogram masking \citep{maskmark2024}, re-recording simulation \citep{dear2023}, invertible embedding \citep{wavmark2023,ideaw2024}, sample-level localization \citep{audioseal2024}, perceptual masking \citep{silentcipher2024}, and vector-quantized representations \citep{discretewm2025}. Their synthesizer independence provides broad compatibility, but prevents insertion from adapting the generating vocoder's internal acoustic representations.

\noindent\textbf{Generative speech watermarking.}
Generation-integrated methods couple watermark insertion to speech synthesis, but differ in the parameters they update and the information they recover. Attributable watermarking fine-tunes speech generators for model attribution \citep{attributable2022}, while Collaborative Watermarking jointly optimizes a HiFi-GAN vocoder and a detector to distinguish synthesized speech \citep{collaborative2024}. TraceableSpeech incorporates frame-wise watermark imprinting into an end-to-end TTS system \citep{traceablespeech2024}. GROOT keeps the diffusion generator fixed and encodes a watermark during diffusion-based synthesis, but its formulation is specific to diffusion generation \citep{groot2024}. EchoSeal instead keeps the pretrained vocoder frozen, trains only lightweight attachment modules, and implements a common multi-bit message interface across feed-forward GAN and iterative diffusion vocoders.

\noindent\textbf{Neural vocoders.}
Neural vocoders include flow-based WaveGlow \citep{waveglow2019} and adversarial MelGAN, Parallel WaveGAN, and UnivNet \citep{melgan2019,parallelwavegan2020,univnet2021}. HiFi-GAN and BigVGAN use feed-forward upsampling, whereas DiffWave performs iterative denoising \citep{hifigan2020,bigvgan2022,diffwave2020}. Their features differ in resolution and propagation dynamics; EchoSeal addresses this heterogeneity with common encoding, injection, and recovery interfaces.

\noindent\textbf{Robustness evaluation.}
Recent benchmarks expose watermark failures under signal transformations and neural codecs \citep{audiomarkbench2024,shallow2025,rawbench2025}. SoundStream, EnCodec, and DAC reconstruct waveforms from learned quantized representations \citep{soundstream2022,encodec2023,dac2023}, while straight-through codec training improves robustness \citep{codecaugment2025}. We therefore report acoustic, conventional-codec, neural-codec, and compound distortions separately.

\noindent\textbf{Positioning of EchoSeal.}
EchoSeal combines in-generation insertion, frozen-vocoder adaptation, multi-bit message conditioning, and a shared interface across heterogeneous vocoder architectures. This design differs from post-hoc systems that operate on completed waveforms and from generation-integrated methods tied to a specific synthesis architecture or generator-update strategy.

\section{Method}

\subsection{Overview of EchoSeal}

\begin{figure*}[t]
\centering
\includegraphics[width=0.85\textwidth]{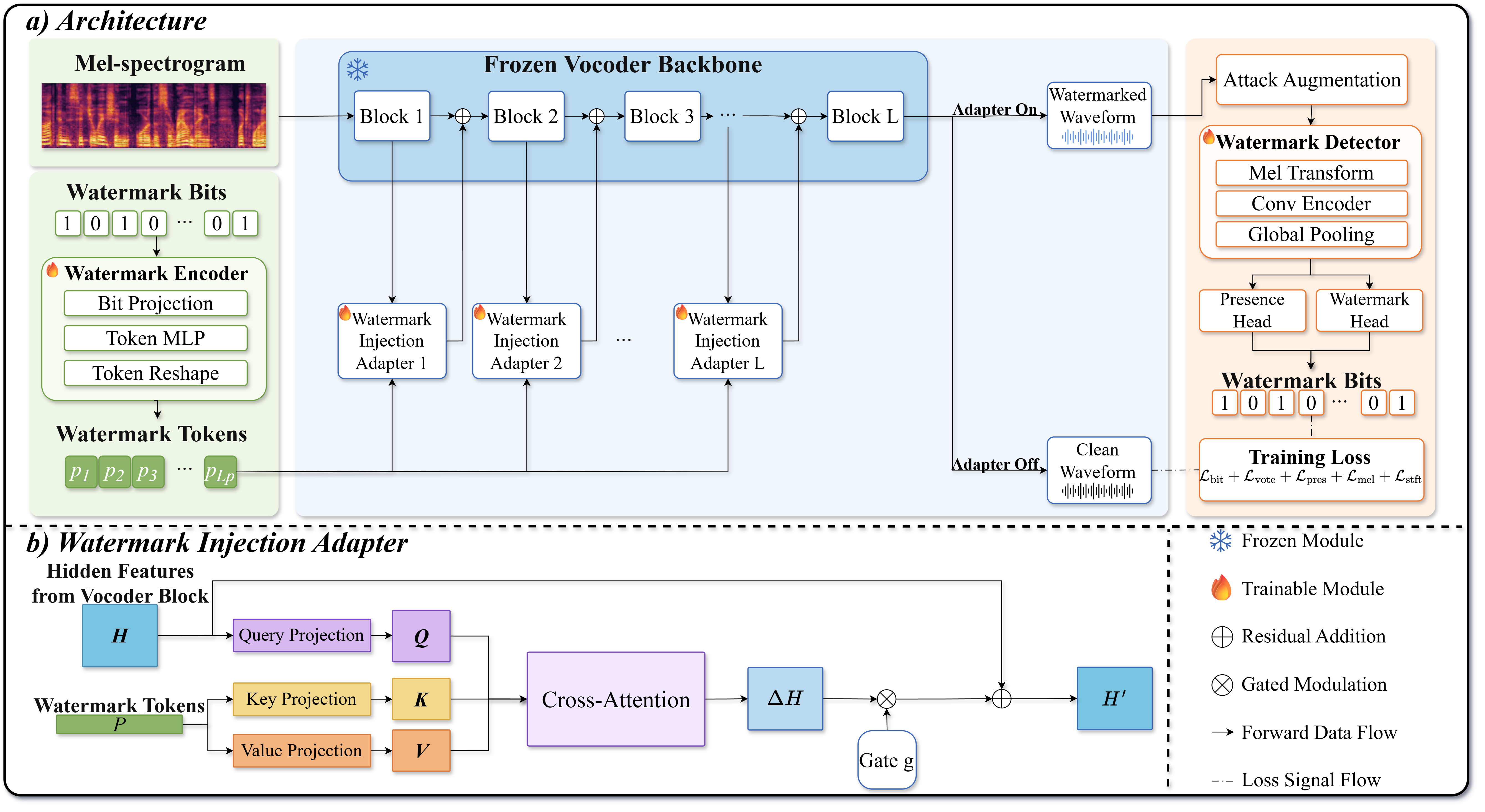}
\caption{Overview of EchoSeal as a capability-preserving adaptation framework for frozen neural vocoders. The pretrained vocoder defines the original synthesis path and remains fixed. A lightweight message-conditioned interface maps binary messages into continuous tokens and injects gated residuals into intermediate vocoder features. The recovery network predicts watermark presence and message bits, while synthesis-preservation constraints limit changes to the original waveform-generation behavior.}
\label{fig:architecture}
\end{figure*}

EchoSeal formulates generative speech watermarking as a capability extension of a frozen neural vocoder. Given an acoustic condition, the pretrained vocoder defines the original synthesis path and remains unchanged throughout training. EchoSeal attaches a lightweight message-conditioned adaptation interface to selected intermediate representations of this frozen backbone. The interface converts a binary message into continuous watermark tokens and injects message-dependent residuals into the synthesis features, while a recovery network predicts watermark presence and message bits from the generated waveform. A synthesis-preservation objective constrains the adapted output to remain close to the output of the original frozen vocoder. EchoSeal therefore consists of four coupled components: a frozen synthesis backbone, a message-conditioned feature adaptation interface, a watermark detection and recovery network, and explicit synthesis-preservation constraints. Figure \ref{fig:architecture} summarizes the complete framework.

\subsection{Frozen Vocoder and Capability-Preserving Formulation}

Given a mel spectrogram $m$ and a $K$-bit message $b\in\{0,1\}^{K}$, let $G_\theta$ denote a pretrained neural vocoder with frozen parameters $\theta$, and let $\phi$ parameterize the trainable watermark modules. The original and message-conditioned synthesis paths are
\begin{equation}
y^{c}=G_\theta(m),
\qquad
y^{w}=G_{\theta,\phi}(m,b).
\end{equation}
The two synthesis paths share all pretrained backbone parameters, and only the message encoder, adaptation modules, and recovery network are optimized. In this work, capability preservation refers specifically to retaining the pretrained synthesis behavior for the same acoustic condition. It is enforced at two levels: parameter-level preservation keeps $\theta$ fixed, while output-level preservation constrains $y^{w}$ to remain acoustically close to $y^{c}$. Disabling the adaptation modules exactly recovers the original vocoder path, whereas enabling them introduces recoverable provenance information through the same frozen synthesis backbone.

\subsection{Watermark-Aware Feature Adaptation}

\noindent\textbf{Message token representation.}
EchoSeal maps the discrete message into a set of continuous watermark tokens. A three-layer MLP message encoder produces
\begin{equation}
P=E(b),\qquad P\in\mathbb{R}^{L_p\times d_p},
\end{equation}
where $L_p$ is the number of tokens and $d_p$ is their dimension. The same token set is shared across adaptation sites, providing a unified message representation for hidden features at different temporal resolutions. Each adaptation site nevertheless uses independent projection layers and a separate learnable gate.

\noindent\textbf{Gated feature injection.}
Let $H_l\in\mathbb{R}^{T_l\times d_l}$ denote the intermediate representation at adaptation site $l$. EchoSeal uses the vocoder features as queries and the watermark tokens as keys and values:
\begin{equation}
Q_l=H_lW_l^Q,\qquad
K_l=PW_l^K,\qquad
V_l=PW_l^V.
\end{equation}
Gated cross-attention transforms the message tokens into a context-dependent residual:
\begin{equation}
\Delta H_l
=
\operatorname{MHA}(Q_l,K_l,V_l)W_l^O,
\qquad
H_l'=H_l+g_l\Delta H_l,
\end{equation}
where $g_l$ is a learnable scalar gate. Because $H_l'$ retains the shape of $H_l$, the adapted representation can be passed directly to the subsequent frozen layers without changing the original backbone interface. The time-varying queries allow the same message to induce different residual patterns according to the local acoustic context.

For BigVGAN and HiFi-GAN, the adaptation modules attach after the input convolution and the first two upsampling stages. For DiffWave, they attach to selected residual blocks and operate during selected reverse-diffusion steps. Only the attachment points differ; all implementations share the same message representation, cross-attention operation, and gated residual formulation.

\subsection{Watermark Detection and Message Recovery}

The recovery network predicts both whether a waveform contains an EchoSeal watermark and which message it carries. It first converts the waveform into a mel spectrogram using the configuration of the corresponding vocoder. A four-stage two-dimensional convolutional encoder with GroupNorm and LeakyReLU extracts acoustic features, followed by global average pooling. Two parallel prediction heads produce a watermark-presence logit $z_{\mathrm{pres}}$ and $K$ message-bit logits $z_{\mathrm{bit}}$.

Presence detection and message recovery are performed in parallel rather than sequentially. In particular, the presence prediction is not used as a hard gate for bit decoding, preventing a single presence error from suppressing an otherwise recoverable message.

\subsection{Temporal Broadcasting and Consensus Decoding}

For an utterance containing $W$ complete windows, EchoSeal broadcasts the same message $b$ to every window. The recovery network produces window-level bit logits $z_{\mathrm{bit}}^{(j)}\in\mathbb{R}^{K}$ for window $j$. The utterance-level consensus logit and final message are
\begin{equation}
\bar z_{\mathrm{bit}}
=
\frac{1}{W}\sum_{j=1}^{W}z_{\mathrm{bit}}^{(j)},
\qquad
\hat b
=
\mathbf{1}\!\left[
\sigma(\bar z_{\mathrm{bit}})\geq 0.5
\right].
\end{equation}
Both window-level predictions and the consensus prediction are supervised during training. Consequently, each region is encouraged to carry locally decodable evidence, while logit-space aggregation allows complementary evidence from different temporal regions to support the final recovery.

\subsection{Training Objective}

Training jointly supervises local message recovery, consensus decoding, watermark presence, and synthesis preservation. The complete objective is
\begin{equation}
\begin{aligned}
\mathcal{L}={}&
\lambda_{\mathrm{bit}}\mathcal{L}_{\mathrm{bit}}
+\lambda_{\mathrm{vote}}\mathcal{L}_{\mathrm{vote}}
+\lambda_{\mathrm{pres}}\mathcal{L}_{\mathrm{pres}}\\
&+\lambda_{\mathrm{mel}}\mathcal{L}_{\mathrm{mel}}
+\lambda_{\mathrm{stft}}\mathcal{L}_{\mathrm{stft}}.
\end{aligned}
\end{equation}
Here, $\mathcal{L}_{\mathrm{bit}}$ and $\mathcal{L}_{\mathrm{vote}}$ supervise window-level and consensus message logits, and $\mathcal{L}_{\mathrm{pres}}$ distinguishes watermarked from unwatermarked waveforms. Given the same mel spectrogram, the original output $y^{c}$ serves as the target for $y^{w}$; $\mathcal{L}_{\mathrm{mel}}$ and the multi-resolution $\mathcal{L}_{\mathrm{stft}}$ constrain acoustic and spectral deviations. During attack-aware training, the same stochastic transformation is applied to both waveforms, and presence, window-level, and consensus losses are additionally computed after transformation. Gradients update only the watermark modules and recovery network.

\section{Experiments}
\label{sec:experiments}

We evaluate four questions: whether EchoSeal (1) adds recoverable messages while preserving pretrained synthesis quality, (2) transfers across feed-forward GAN and iterative diffusion vocoders, (3) generalizes to unseen speakers and languages under transmission distortions, and (4) scales with payload rate and computational footprint.

\subsection{Experimental Setup}

\noindent\textbf{Datasets.}
We train on LJSpeech-1.1, which contains 13,100 single-speaker English utterances and approximately 24 hours of speech \citep{ljspeech2017}. BigVGAN uses 100-band mel spectrograms at 24 kHz, whereas HiFi-GAN and DiffWave use 80-band mel spectrograms at 22.05 kHz. All three configurations use a hop size of 256. For out-of-domain evaluation, we use the multi-speaker English corpus LibriTTS and the multi-speaker Mandarin corpus AISHELL-3 \citep{libritts2019,aishell32021}; neither corpus is used for training. GT denotes recorded reference speech; Clean and WM denote frozen-vocoder outputs from the same mel input without and with watermark conditioning, respectively.

\noindent\textbf{Model configuration.}
EchoSeal uses publicly released pretrained BigVGAN, HiFi-GAN, and DiffWave models as frozen synthesis backbones; only the message encoder, adaptation modules, and recovery network are optimized. These trainable components contain 1.22M, 1.52M, and 1.98M parameters for DiffWave, HiFi-GAN, and BigVGAN, respectively. AudioSeal, WavMark, and GROOT use their officially released checkpoints or public implementations. The main configuration represents a 16-bit message using 16 tokens of dimension 128. The message encoder is a three-layer MLP with hidden dimension 256; cross-attention has dimension 128 and four heads, with learnable gates initialized to 0.02. The recovery network uses a four-stage convolutional encoder with channel widths $[32,64,128,256]$ and parallel presence and message heads. BigVGAN and HiFi-GAN attach adapters after the input convolution and first two upsampling stages; DiffWave attaches them to residual blocks 10 and 20 during the final two reverse-diffusion steps. For a $T$-second window carrying a $K$-bit message, the nominal payload rate is $R=K/T$ bps; all methods are compared at 16 bps in the main experiments.

\noindent\textbf{Training protocol.}
All trainable modules are optimized with AdamW using a learning rate of $10^{-4}$, $(\beta_1,\beta_2)=(0.8,0.99)$, weight decay of $10^{-4}$, and a gradient-norm clipping threshold of 100. Training uses three NVIDIA GeForce RTX 3080 Ti GPUs with automatic mixed precision, a batch size of one per GPU, and random seed 1234. Clean training uses $\lambda_{bit}=10$, $\lambda_{pres}=2$, $\lambda_{mel}=0.5$, and $\lambda_{stft}=0.05$. Temporal-broadcast models additionally use $\lambda_{vote}=10$.

EchoSeal follows a two-stage schedule. The first stage uses undistorted waveforms to establish a decodable message channel under the synthesis-preservation losses. The second stage initializes from this model and introduces post-attack supervision, shifting optimization from message insertion to recovery after transmission.

\noindent\textbf{Attack protocol.}
Robustness evaluation covers acoustic transformations, lossy codecs, and chained compound attacks. Acoustic transformations include noise, resampling, filtering, cropping, echo, time stretching, and dither. Codec transformations include the conventional MP3, Opus, and AAC codecs, together with the neural codec EnCodec. Attack-aware training uses a milder subset of these conditions to avoid merely replaying the evaluation set. For example, Gaussian-noise training primarily uses 20 and 15 dB, whereas testing uses a stronger fixed grid of 20, 10, and 5 dB for Gaussian and pink noise. The test set additionally includes neural-codec settings and compound attacks not used during training. Each compound attack applies one acoustic transformation followed by one codec transformation.

\noindent\textbf{Metrics.}
Fidelity evaluation combines objective measures with a MOS-predictive perceptual measure. PESQ-WB and STOI are computed at 16 kHz, spectral SSIM at the native sampling rate of each vocoder, and DNSMOS is reported as a non-intrusive MOS predictor \citep{pesq2001,stoi2011,ssim2004,dnsmos2022}. Message recovery is measured by bit accuracy (ACC). Detection on unwatermarked speech is evaluated using FPR, AUROC, EER, TPR@1\%FPR, and TPR@0.1\%FPR. Efficiency is measured by the number of trainable parameters, watermark-module storage, and end-to-end inference latency.

\subsection{Capability Preservation of Frozen Vocoders}

\begin{table}[!t]
\centering
{\small
\setlength{\tabcolsep}{1mm}
\begin{tabular*}{\columnwidth}{@{\extracolsep{\fill}}lccccc@{}}
\toprule
Method & PESQ$\uparrow$ & STOI$\uparrow$ & SSIM$\uparrow$ & DNSMOS$\uparrow$ & ACC$\uparrow$ \\
\midrule
\rowcolor{gray!15}
\multicolumn{6}{c}{\textit{Post-hoc deep-learning watermarking}} \\
AudioSeal & 4.4227 & 0.9981 & 0.8499 & 3.1763 & 1.0000 \\
WavMark & 4.2315 & 0.9983 & 0.8134 & 3.2685 & 1.0000 \\
\midrule
\rowcolor{gray!15}
\multicolumn{6}{c}{\textit{Generative watermarking on DiffWave}} \\
DiffWave & 3.4694 & 0.9689 & 0.8449 & 3.4417 & -- \\
GROOT & 3.2755 & 0.9581 & 0.8127 & 3.2038 & 0.9898 \\
\textbf{Ours[DiffWave]} & 3.3684 & 0.9628 & 0.8265 & 3.3227 & 0.9995 \\
\midrule
\rowcolor{gray!15}
\multicolumn{6}{c}{\textit{Generative watermarking on HiFi-GAN}} \\
HiFi-GAN & 3.6427 & 0.9815 & 0.9460 & 3.5392 & -- \\
\textbf{Ours[HiFi-GAN]} & 3.6388 & 0.9815 & 0.9392 & 3.5392 & 0.9968 \\
\midrule
\rowcolor{gray!15}
\multicolumn{6}{c}{\textit{Generative watermarking on BigVGAN}} \\
BigVGAN & 4.4089 & 0.9969 & 0.9749 & 3.5292 & -- \\
\textbf{Ours[BigVGAN]} & 4.3981 & 0.9965 & 0.9677 & 3.5317 & 1.0000 \\
\bottomrule
\end{tabular*}
}
\caption{Effect of message insertion during generation on LJSpeech. Native vocoder rows serve as unwatermarked references, and ACC is reported only for systems that produce a decodable message.}
\label{tab:fidelity_clean}
\end{table}

\noindent\textbf{Fidelity relative to the frozen backbones.}
Table \ref{tab:fidelity_clean} compares each EchoSeal-enabled vocoder with its original frozen synthesis path. On BigVGAN and HiFi-GAN, PESQ decreases by only 0.0108 and 0.0039, SSIM by 0.0072 and 0.0068, and STOI and DNSMOS remain nearly unchanged. EchoSeal-DiffWave incurs a larger fidelity cost, but still improves over GROOT by 0.0929 PESQ, 0.0047 STOI, 0.0138 SSIM, and 0.1189 DNSMOS. Thus, the frozen backbone and synthesis-preservation objective constrain quality changes across both feed-forward and iterative vocoders.

\subsection{Watermark Recovery and Generalization}

\noindent\textbf{Clean message recovery.}
EchoSeal obtains clean ACC values of 0.9995, 0.9968, and 1.0000 on DiffWave, HiFi-GAN, and BigVGAN, respectively (Table \ref{tab:fidelity_clean}). Near-error-free recovery on both feed-forward and iterative vocoders indicates that the adaptation interface is not tied to a single generation mechanism.

\begin{table}[!t]
\centering
{\small
\setlength{\tabcolsep}{1mm}
\begin{tabular}{lccccc}
\toprule
Test set & FPR$\downarrow$ & AUROC$\uparrow$ & EER$\downarrow$ & \multicolumn{2}{c}{TPR at FPR$\uparrow$} \\
\cmidrule(lr){5-6}
& & & & 1\% & 0.1\% \\
\midrule
LJSpeech GT & 0.000 & 1.000 & 0.000 & 1.000 & 1.000 \\
LJSpeech Clean & 0.000 & 1.000 & 0.000 & 1.000 & 1.000 \\
LibriTTS GT & 0.008 & 0.997 & 0.019 & 0.962 & 0.908 \\
LibriTTS Clean & 0.004 & 0.998 & 0.015 & 0.974 & 0.931 \\
AISHELL-3 GT & 0.003 & 0.998 & 0.016 & 0.971 & 0.925 \\
AISHELL-3 Clean & 0.001 & 0.999 & 0.012 & 0.981 & 0.946 \\
\bottomrule
\end{tabular}
}
\caption{Operating-point behavior of the presence detector on unwatermarked speech. The table reports false alarms at the selected threshold together with threshold-independent and low-FPR detection measures.}
\label{tab:false_positive}
\end{table}

\noindent\textbf{False positives on unwatermarked speech.}
Table \ref{tab:false_positive} reports zero false positives and an AUROC of 1.000 on both in-domain sets. The most difficult condition, LibriTTS GT, retains an FPR of 0.008 and an AUROC of 0.997; at 0.1\% FPR, TPR remains 0.908--0.946 across all out-of-domain conditions. These results show that the detector preserves separation between watermarked and unwatermarked speech for unseen speakers and languages.

\begin{table}[!t]
\centering
{\small
\setlength{\tabcolsep}{1mm}
\begin{tabular}{lccccc}
\toprule
Pair & PESQ$\uparrow$ & STOI$\uparrow$ & SSIM$\uparrow$ & DNSMOS$\uparrow$ & ACC$\uparrow$ \\
\midrule
\multicolumn{6}{l}{\textit{LibriTTS}} \\
GT vs Clean & 4.4591 & 0.9967 & 0.9809 & 3.5389 & -- \\
GT vs WM & 4.4260 & 0.9964 & 0.9757 & 3.5352 & 0.9873 \\
Clean vs WM & 4.4750 & 0.9996 & 0.9945 & 3.5352 & 0.9873 \\
\midrule
\multicolumn{6}{l}{\textit{AISHELL-3}} \\
GT vs Clean & 4.1497 & 0.9909 & 0.9750 & 3.3397 & -- \\
GT vs WM & 4.0795 & 0.9901 & 0.9664 & 3.3365 & 0.9710 \\
Clean vs WM & 4.4100 & 0.9990 & 0.9910 & 3.3365 & 0.9710 \\
\bottomrule
\end{tabular}
}
\caption{Cross-domain behavior of the BigVGAN implementation. LibriTTS and AISHELL-3 are evaluated without additional training, separating vocoder quality from watermark-induced changes.}
\label{tab:ood_fidelity}
\end{table}

\noindent\textbf{Out-of-domain generalization.}
Without additional training, EchoSeal reaches ACC values of 0.9873 on LibriTTS and 0.9710 on AISHELL-3 (Table \ref{tab:ood_fidelity}). Relative to GT-vs-Clean synthesis, PESQ decreases by 0.0331 and 0.0702 and SSIM by 0.0052 and 0.0086, while STOI and DNSMOS change by at most 0.0037. Recovery on AISHELL-3 therefore extends beyond both the training speakers and the training language.

\subsection{Robustness under Transmission Distortions}

\begin{table}[!t]
\centering
{\small
\setlength{\tabcolsep}{0.5mm}
\begin{tabular*}{\columnwidth}{@{\extracolsep{\fill}}lcccccc@{}}
\toprule
Attack & \begin{tabular}[c]{@{}c@{}}Audio\\Seal\end{tabular} & \begin{tabular}[c]{@{}c@{}}Wav\\Mark\end{tabular} & GROOT & \begin{tabular}[c]{@{}c@{}}Ours\\{[}DW{]}\end{tabular} & \begin{tabular}[c]{@{}c@{}}Ours\\{[}HFG{]}\end{tabular} & \begin{tabular}[c]{@{}c@{}}Ours\\{[}BVG{]}\end{tabular} \\
\midrule
GN 20 dB & 0.9546 & 0.7456 & 0.9921 & 0.9928 & 0.9983 & \textbf{0.9990} \\
GN 10 dB & 0.7901 & 0.5576 & 0.9898 & 0.9909 & 0.9906 & \textbf{0.9926} \\
GN 5 dB & 0.6795 & 0.5229 & 0.9646 & 0.9691 & 0.9638 & \textbf{0.9756} \\
PN 20 dB & 0.9428 & 0.8534 & 0.9919 & \textbf{0.9966} & 0.9963 & 0.9921 \\
PN 10 dB & 0.7541 & 0.6143 & \textbf{0.9869} & 0.9679 & 0.9686 & 0.9706 \\
PN 5 dB & 0.6524 & 0.5526 & \textbf{0.9798} & 0.9526 & 0.9508 & 0.9676 \\
RS 16 kHz & \textbf{1.0000} & \textbf{1.0000} & 0.9857 & 0.9929 & 0.9903 & 0.9961 \\
RS 12 kHz & \textbf{1.0000} & \textbf{1.0000} & 0.9796 & 0.9965 & 0.9913 & 0.9911 \\
LPF 4 kHz & \textbf{1.0000} & \textbf{1.0000} & 0.9796 & 0.9881 & 0.9855 & 0.9886 \\
HPF 300 Hz & \textbf{1.0000} & \textbf{1.0000} & 0.9858 & 0.9529 & 0.9685 & 0.9993 \\
BPF 0.3--3.4 kHz & \textbf{1.0000} & \textbf{1.0000} & 0.9723 & 0.9766 & 0.9519 & 0.9899 \\
Crop 0.8 & 0.9998 & \textbf{1.0000} & 0.9760 & 0.9646 & 0.9903 & 0.9988 \\
Echo 100 ms & 0.9984 & 0.9716 & 0.9949 & 0.9964 & 0.9921 & \textbf{0.9994} \\
TS 0.9 & 0.5169 & 0.9898 & 0.7474 & 0.9939 & 0.9854 & \textbf{0.9986} \\
TS 1.1 & 0.4650 & 0.9861 & 0.6816 & 0.9696 & 0.9880 & \textbf{0.9995} \\
Dither 12b & \textbf{1.0000} & 0.9998 & 0.9934 & 0.9954 & 0.9978 & 0.9998 \\
\midrule
Average & 0.8596 & 0.8621 & 0.9501 & 0.9810 & 0.9818 & \textbf{0.9912} \\
\bottomrule
\end{tabular*}
}
\caption{Robustness to signal-level transformations. Entries report bit accuracy after perturbing the watermarked waveform, and the final row averages all attacks. GN/PN denote Gaussian/pink noise; RS denotes resampling; LPF/HPF/BPF denote low-, high-, and band-pass filtering; TS denotes time stretch; DW/HFG/BVG denote DiffWave, HiFi-GAN, and BigVGAN.}
\label{tab:acoustic_attacks}

\end{table}

\noindent\textbf{Acoustic transformations.} Performance remains consistently high across heterogeneous vocoders and acoustic transformations. Averaged over the 16 attacks in Table~\ref{tab:acoustic_attacks}, the three implementations obtain ACC values between 0.9810 and 0.9912, compared with 0.9501 for GROOT. This pattern is consistent with the distributed injection design: cross-attention derives message-conditioned residuals from local acoustic representations, while multiple attachment sites and independently learned gates place complementary watermark evidence at different levels of the synthesis hierarchy. The detector can draw on these complementary cues rather than depend on a single local waveform pattern that may be removed by noise, filtering, resampling, or temporal modification.

\begin{table}[!t]
\centering
{\small
\setlength{\tabcolsep}{0.5mm}
\begin{tabular*}{\columnwidth}{@{\extracolsep{\fill}}lcccccc@{}}
\toprule
Codec & \begin{tabular}[c]{@{}c@{}}Audio\\Seal\end{tabular} & \begin{tabular}[c]{@{}c@{}}Wav\\Mark\end{tabular} & GROOT & \begin{tabular}[c]{@{}c@{}}Ours\\{[}DW{]}\end{tabular} & \begin{tabular}[c]{@{}c@{}}Ours\\{[}HFG{]}\end{tabular} & \begin{tabular}[c]{@{}c@{}}Ours\\{[}BVG{]}\end{tabular} \\
\midrule
MP3 64 kbps & \textbf{1.0000} & 0.9999 & 0.9847 & 0.9850 & 0.9905 & 0.9985 \\
MP3 32 kbps & \textbf{1.0000} & 0.9883 & 0.9849 & 0.9789 & 0.9916 & 0.9913 \\
MP3 16 kbps & 0.9779 & 0.7519 & \textbf{0.9843} & 0.9686 & 0.9661 & 0.9828 \\
Opus 64 kbps & \textbf{1.0000} & \textbf{1.0000} & 0.9863 & 0.9876 & 0.9914 & 0.9996 \\
Opus 32 kbps & \textbf{1.0000} & 0.9998 & 0.9848 & 0.9811 & 0.9891 & 0.9986 \\
Opus 16 kbps & 0.9925 & 0.9499 & 0.9847 & 0.9784 & 0.9783 & \textbf{0.9928} \\
AAC 64 kbps & 0.4700 & \textbf{1.0000} & 0.6937 & 0.9986 & 0.9908 & 0.9988 \\
AAC 32 kbps & 0.4648 & 0.9933 & 0.6488 & 0.9945 & 0.9896 & \textbf{0.9953} \\
AAC 16 kbps & 0.4685 & 0.9506 & 0.6374 & 0.9604 & 0.9756 & \textbf{0.9865} \\
EnCodec 24 kbps & 0.9256 & 0.5565 & 0.7925 & \textbf{0.9986} & 0.9818 & 0.9941 \\
EnCodec 12 kbps & 0.8429 & 0.5514 & 0.8078 & 0.9846 & 0.9779 & \textbf{0.9933} \\
EnCodec 6 kbps & 0.6384 & 0.5574 & 0.7767 & 0.9767 & 0.9689 & \textbf{0.9904} \\
EnCodec 3 kbps & 0.5339 & 0.5469 & 0.7495 & \textbf{0.9684} & 0.9440 & 0.9634 \\
EnCodec 1.5 kbps & 0.5030 & 0.5521 & 0.7489 & 0.8231 & \textbf{0.8691} & 0.8631 \\
\midrule
Average & 0.7727 & 0.8141 & 0.8404 & 0.9703 & 0.9718 & \textbf{0.9820} \\
\bottomrule
\end{tabular*}
}
\caption{Robustness to lossy reconstruction. Watermarked waveforms are passed through waveform codecs or EnCodec before decoding, and the final row averages all bitrate settings.}
\label{tab:codec_attacks}

\end{table}

\noindent\textbf{Conventional and neural codecs.} The same robustness carries over from signal-level perturbations to lossy codec reconstruction. Across the 14 conditions in Table~\ref{tab:codec_attacks}, average ACC ranges from 0.9703 to 0.9820 for our three implementations, whereas GROOT reaches 0.8404. All three remain above 0.9604 when MP3, Opus, and AAC are reduced to 16 kbps. In-generation insertion lets message-conditioned residuals pass through waveform synthesis together with the speech content; attack-aware training then encourages the recovery network to retain cues that survive lossy reconstruction, and logit-level consensus combines the evidence recovered from individual windows.

\begin{table}[!t]
\centering
{\small
\setlength{\tabcolsep}{1mm}
\begin{tabular*}{\columnwidth}{@{\extracolsep{\fill}}lcccccc@{}}
\toprule
Attack & \begin{tabular}[c]{@{}c@{}}Audio\\Seal\end{tabular} & \begin{tabular}[c]{@{}c@{}}Wav\\Mark\end{tabular} & GROOT & \begin{tabular}[c]{@{}c@{}}Ours\\{[}DW{]}\end{tabular} & \begin{tabular}[c]{@{}c@{}}Ours\\{[}HFG{]}\end{tabular} & \begin{tabular}[c]{@{}c@{}}Ours\\{[}BVG{]}\end{tabular} \\
\midrule
GN+MP3 & 0.7565 & 0.5509 & 0.9236 & 0.9748 & 0.9808 & \textbf{0.9899} \\
PN+Opus & 0.8156 & 0.6590 & 0.9464 & 0.9822 & 0.9766 & \textbf{0.9854} \\
LPF+MP3 & \textbf{1.0000} & 0.9851 & 0.9574 & 0.9504 & 0.9799 & 0.9876 \\
BPF+Opus & \textbf{0.9998} & 0.9989 & 0.8780 & 0.9664 & 0.9510 & 0.9796 \\
RS+Opus & \textbf{0.9999} & 0.9998 & 0.9867 & 0.9428 & 0.9901 & 0.9965 \\
Echo+AAC & 0.5089 & 0.9649 & 0.6333 & 0.9819 & 0.9896 & \textbf{0.9909} \\
Crop+MP3 & \textbf{0.9993} & 0.9850 & 0.9794 & 0.9645 & 0.9889 & 0.9873 \\
GN+EnCodec & 0.5531 & 0.5264 & 0.7751 & 0.8569 & 0.8988 & \textbf{0.9055} \\
\midrule
Average & 0.8291 & 0.8337 & 0.8850 & 0.9525 & 0.9695 & \textbf{0.9778} \\
\bottomrule
\end{tabular*}
}
\caption{Robustness to chained transmission distortions. Each setting applies an acoustic transform followed by codec reconstruction, and entries report bit accuracy after the complete chain.}
\label{tab:compound_attacks}
\end{table}

\noindent\textbf{Compound distortions.} Chained attacks provide a stricter test because each operation acts on an already transformed waveform. Even under these conditions, the three implementations average 0.9525--0.9778 ACC in Table~\ref{tab:compound_attacks}, surpassing GROOT at 0.8850. The result reflects the complementary roles of the framework components: message-conditioned adapters distribute evidence across synthesis levels, attack-aware training preserves recoverable cues through successive transformations, and temporal consensus reconciles the predictions obtained from different windows. Their combination supports consistent decoding after acoustic processing and lossy coding occur in sequence.

\subsection{Ablation Studies}

Table~\ref{tab:ablation} isolates five design choices under the same frozen BigVGAN configuration. Unless explicitly removed, all other components and hyperparameters remain unchanged. The token-encoder ablation replaces the three-layer MLP with a single linear projection replicated across token positions. The cross-attention ablation replaces token-to-feature attention with message-conditioned feature-wise linear modulation (FiLM). The fixed-gate variant keeps each injection gate at its initialization value. The remaining two variants remove logit-level consensus across windows and the second-stage attack training, respectively.

\begin{table}[!t]
\centering
{\small
\setlength{\tabcolsep}{0.4mm}
\begin{tabular*}{\columnwidth}{@{\extracolsep{\fill}}lccccc@{}}
\toprule
Variant
& PESQ$\uparrow$
& SSIM$\uparrow$
& \begin{tabular}[c]{@{}c@{}}Clean\\ACC$\uparrow$\end{tabular}
& \begin{tabular}[c]{@{}c@{}}Acoustic\\ACC$\uparrow$\end{tabular}
& \begin{tabular}[c]{@{}c@{}}Codec\\ACC$\uparrow$\end{tabular} \\
\midrule
Full EchoSeal & 4.3981 & 0.9677 & 1.0000 & 0.9912 & 0.9820 \\
w/o Token Encoder & 4.2176 & 0.8874 & 0.8427 & 0.6335 & 0.5218 \\
w/o Cross-Attention & 4.1540 & 0.9150 & 0.9820 & 0.9120 & 0.8780 \\
w/o Learnable Gate & 3.8126 & 0.7918 & 0.9084 & 0.7516 & 0.6643 \\
w/o Temporal Consensus & 4.3981 & 0.9677 & 0.9995 & 0.9072 & 0.8246 \\
w/o Attack Training & 4.4035 & 0.9714 & 0.9997 & 0.6824 & 0.4683 \\
\bottomrule
\end{tabular*}
}
\caption{Ablation study on EchoSeal-BigVGAN at 16 bps. Acoustic and codec ACC are averaged over the attack conditions in Tables~\ref{tab:acoustic_attacks} and~\ref{tab:codec_attacks}, respectively.}
\label{tab:ablation}
\end{table}

The complete model achieves clean, acoustic, and codec ACC values of 1.0000, 0.9912, and 0.9820. Replacing the token encoder with direct projection reduces these values to 0.8427, 0.6335, and 0.5218, showing that a shared continuous token representation is important beyond simple message projection. Replacing cross-attention with FiLM retains a clean ACC of 0.9820, but reduces acoustic and codec ACC to 0.9120 and 0.8780, respectively; PESQ and SSIM also decrease to 4.1540 and 0.9150. These results show that channel-wise message modulation is effective for clean recovery, while token-to-feature attention provides a better fidelity--robustness trade-off under transmission distortions. Fixing the injection gates also reduces PESQ from 4.3981 to 3.8126 and codec ACC from 0.9820 to 0.6643, demonstrating that a fixed residual scale cannot effectively balance message strength and synthesis preservation.

Temporal consensus and attack training serve complementary roles. Removing consensus changes clean ACC by only 0.0005, but reduces acoustic and codec ACC by 0.0840 and 0.1574, respectively, showing that cross-window aggregation primarily contributes after transmission distortion. Removing attack training increases PESQ and SSIM by only 0.0054 and 0.0037, while decreasing acoustic and codec ACC by 0.3088 and 0.5137. This trade-off supports the two-stage optimization strategy: temporal consensus combines distributed evidence, whereas attack supervision makes that evidence recoverable after lossy transmission. Together, the ablations show that message conditioning, gated injection, temporal consensus, and attack training provide complementary gains in fidelity and robust recovery.

\subsection{Scalability and Efficiency}

\begin{table}[!t]
\centering
{\small
\begin{tabular*}{\columnwidth}{@{\extracolsep{\fill}}lccccc@{}}
\toprule
Capacity & PESQ$\uparrow$ & STOI$\uparrow$ & SSIM$\uparrow$ & DNSMOS$\uparrow$ & ACC$\uparrow$ \\
\midrule
8 bps & 4.3996 & 0.9963 & 0.9713 & 3.5335 & 1.0000 \\
16 bps & 4.3981 & 0.9965 & 0.9677 & 3.5317 & 1.0000 \\
32 bps & 4.3865 & 0.9968 & 0.9648 & 3.5305 & 1.0000 \\
48 bps & 4.3819 & 0.9945 & 0.9609 & 3.5190 & 0.9986 \\
64 bps & 4.3773 & 0.9922 & 0.9569 & 3.5074 & 0.9772 \\
\bottomrule
\end{tabular*}
}
\caption{Scaling message rate with a frozen BigVGAN backbone. The payload rate is varied through message length and token count while the vocoder parameters remain fixed.}
\label{tab:capacity}
\end{table}

\noindent\textbf{Payload rate.} EchoSeal exhibits a gradual fidelity--recovery trade-off as the payload rate increases. Table \ref{tab:capacity} shows no bit errors from 8 to 32 bps on the evaluated test set, an ACC of 0.9986 at 48 bps, and an ACC of 0.9772 at 64 bps. From 8 to 64 bps, PESQ, SSIM, and DNSMOS decrease by only 0.0223, 0.0144, and 0.0261, respectively. The main 16-bps setting obtains a PESQ of 4.3981, an SSIM of 0.9677, and an ACC of 1.0000, providing a balanced operating point between payload rate and generation fidelity.

\begin{table}[!t]
\centering
{\small
\setlength{\tabcolsep}{1mm}
\begin{tabular*}{\columnwidth}{@{\extracolsep{\fill}}lccc@{}}
\toprule
Method
& \begin{tabular}[c]{@{}c@{}}Trainable\\Params$\downarrow$\end{tabular}
& \begin{tabular}[c]{@{}c@{}}Watermark\\Module Size$\downarrow$\end{tabular}
& \begin{tabular}[c]{@{}c@{}}Inference\\Time$\downarrow$\end{tabular} \\
\midrule
GROOT & 250.28M & 954.75 MB & $123.89 \pm 4.14$ ms \\
Ours[DiffWave] & \textbf{1.22M} & \textbf{4.82 MB} & $103.14 \pm 7.31$ ms \\
Ours[HiFi-GAN] & 1.52M & 5.79 MB & $\mathbf{20.72 \pm 1.69}$ ms \\
Ours[BigVGAN] & 1.98M & 7.55 MB & $95.15 \pm 2.67$ ms \\
\bottomrule
\end{tabular*}
}
\caption{Parameter footprint and end-to-end inference latency (mean $\pm$ standard deviation over 100 runs after 10 warm-up iterations).}
\label{tab:efficiency}
\end{table}

EchoSeal requires only 1.22--1.98M trainable parameters and 4.82--7.55 MB of watermark modules, compared with 250.28M parameters and 954.75 MB for GROOT. This corresponds to 126--205$\times$ fewer trainable parameters and 126--198$\times$ less module storage. All three variants also reduce end-to-end latency; EchoSeal-HiFi-GAN is the fastest at $20.72 \pm 1.69$ ms, compared with $123.89 \pm 4.14$ ms for GROOT. These results support the central lightweight-adaptation claim: EchoSeal adds watermarking capability through compact plug-in modules without copying or updating the complete synthesis backbone.

\FloatBarrier

\section{Conclusion}

We presented EchoSeal, a lightweight message-conditioned adaptation framework that enables frozen neural vocoders to acquire watermarking capability while preserving their pretrained synthesis behavior. Instead of modifying the generated waveform or retraining the vocoder backbone, EchoSeal introduces a lightweight adaptation interface that injects message information into intermediate acoustic representations. The same adaptation mechanism can be transferred across GAN-based and diffusion-based vocoders by modifying only the attachment points while keeping the backbone and core watermark components unchanged. Extensive experiments demonstrate that EchoSeal achieves reliable watermark recovery, low false-positive rates, and robustness against acoustic, codec, and compound distortions with minimal additional parameters. These results establish intermediate vocoder representations as an effective interface for extending frozen vocoders without altering their synthesis behavior. Future work will investigate whether the same lightweight adaptation interface can support other conditional capabilities, such as speaker, emotion, and accent control, while preserving frozen-vocoder synthesis quality.

\section*{Acknowledgments}

This work was supported in part by the Major Special Science and Technology Program in the Industrial Field of the Yunnan Provincial Department of Science and Technology (Grant No. 202602AD080006), the Enterprise-led ``Unveiling the List'' Project of the Yunnan Provincial Department of Education (Grant No. FWCY-QYCT2025001), and the Open-Fund Project of the Yunnan Provincial Key Laboratory of Media Convergence (Grant No. YNMCKEY220252206).

\bibliography{references}

\end{document}